\documentclass[%
 reprint,
superscriptaddress,
noeprint,
amsmath, amssymb,
aps,
pra,
]{revtex4-2}

\usepackage{graphicx}%
\usepackage{dcolumn}%
\usepackage{bm}%
\usepackage{xcolor} 

\usepackage{siunitx}
\usepackage{xspace}
\usepackage{braket}

\DeclareSIUnit\bohr{\text {\ensuremath {a}}_{0}}
\DeclareSIUnit\gauss{\text{G}}

\usepackage{marginnote} %

\newcommand{\Cs}{$^{133}$Cs\xspace}
\newcommand{\Li}{$^6$Li\xspace}

\usepackage{placeins}
\usepackage{hyperref}%

\begin{document}

\title{The heavy Fermi polaron III: Ramsey interferometry}

\author{Michael Rautenberg}
\thanks{These authors contributed equally to this work.}
\author{Tobias Krom}%
\thanks{These authors contributed equally to this work.}
\affiliation{%
 Physikalisches Institut, Universität Heidelberg, 69120 Heidelberg, Germany
}%

\author{Eugen Dizer}
\author{Moritz Drescher}
\author{Olivier Bleu}
\author{Tilman Enss}
\author{Richard Schmidt}
\author{Manfred Salmhofer}
\affiliation{
 Institut für Theoretische Physik, Universität Heidelberg, 69120 Heidelberg, Germany
}%

\author{Lauriane Chomaz}
\author{Matthias Weidemüller}%
\email{weidemueller@uni-heidelberg.de}
\affiliation{%
 Physikalisches Institut, Universität Heidelberg, 69120 Heidelberg, Germany
}%

\date{\today}%

\begin{abstract}

We investigate time-domain Ramsey and spin-echo interferometry with an ultracold atomic mixture of \Cs atoms immersed in a bath of quantum-degenerate fermionic \Li. The impurity is coherently coupled between a non-interacting state and a state with tunable interactions with the bath, allowing us to access distinct dynamical regimes from polaron formation dynamics to its long-time thermal dephasing. 
For various interactions, we find that the Fourier transform of the time-domain Ramsey response matches corresponding measurements in the frequency domain through injection spectroscopy. The Ramsey and spin-echo signals are well described by calculations based on a functional determinant approach assuming a static impurity, provided that finite-temperature effects are included. These thermal effects mask the power-law decay of the interferometric contrast associated with the Anderson orthogonality catastrophe.
\end{abstract}

\maketitle

Ultracold atoms provide a versatile platform to study collective quantum phenomena in a well-controlled environment. In fermionic systems, the characteristic timescale of the many-body dynamics, the Fermi timescale $\tau_\mathrm{F} = \hbar/E_\mathrm{F}$ is on the order of microseconds, enabling the direct observation of many-body phenomena in the time domain \cite{Giorgini2008_Theory}.
In ultracold gases, polarons --- quasiparticles formed by impurities dressed by excitations of a surrounding quantum bath \cite{Parish2025_Fermi, Grusdt2025_Impurities, Massignan2026_Polarons} --- have been investigated using interferometric protocols that probe the different stages of their time evolution. Such protocols have been implemented both in systems where a certain internal state of an ensemble of trapped atoms acts as impurity \cite{Skou2021_Nonequilibrium, Etrych2025_Universal, Morgen2025_Quantum} as well as in mixtures of two atomic species \cite{Cetina2015_Decoherence, Cetina2016_Ultrafast}.
The latter case also enables the study of heavy Fermi polarons, approaching the limiting case of an infinitely heavy, \textit{i.e.} static, impurity, where the problem is exactly solvable. In this case, the many-body state with the interacting impurity becomes orthogonal to the non-interacting impurity on top of the Fermi sea in the thermodynamic limit, a phenomenon referred to as ``Anderson orthogonality catastrophe" (AOC) \cite{Anderson1967_Infrared, Mahan1967_Excitons, Nozieres1969_Singularities}. 

\begin{figure}[bt!]
    \centering
    \includegraphics[width=.9\linewidth]{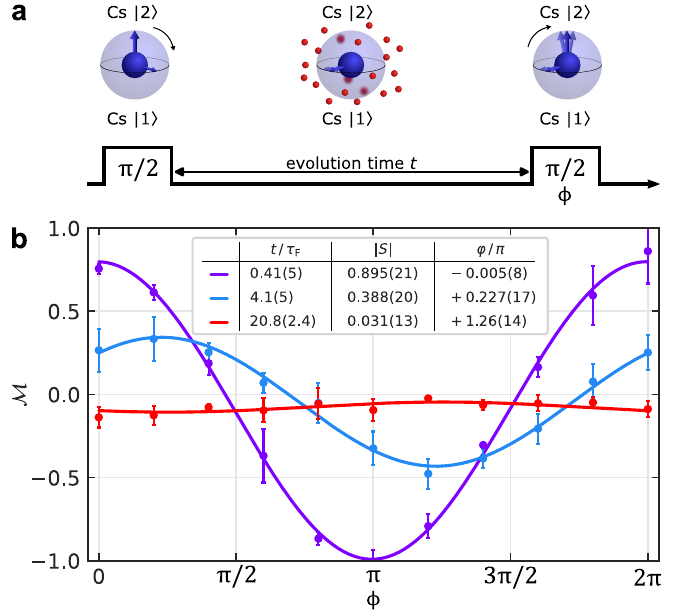} %
    \caption{\textbf{(a)} Ramsey protocol: A $\pi/2$-pulse creates a superposition of two internal \Cs impurity states (blue), where only Cs$\ket{1}$ interacts with the surrounding \Li bath (red) with tunable interactions (parametrized by the Li-Cs$\ket{1}$ $s$-wave scattering length $a$), while Cs$\ket{2}$ effectively does not interact with the bath. After a variable time $t$ of free evolution, the interferometry is completed with a second $\pi/2$-pulse with a relative phase $\phi$ compared to the first pulse. Spin echoes are realized by inserting an additional $\pi$-pulse after half of the free evolution time $t/2$. \textbf{(b)} Determination of the Ramsey contrast  $S(t)$ from measuring the impurity magnetization $\mathcal{M}$ of the pseudo-spin as a function of the phase $\phi$. Shown are three examples at increasing time $t$ (first column of the legend) with the resulting fit parameters $|S|$ and $\varphi$ (following columns).  %
    }
    \label{fig:Ramsey_Fig1}
\end{figure}

Time-domain Ramsey interferometry measures the overlap $S(t) = \bra{\psi_0}\exp(i\hat{H}_0t/\hbar) \exp(-i\hat{H}t/\hbar) \ket{\psi_0}$ of a time‑evolved quantum state $\psi_0$ under the Hamiltonian $\hat{H}$ (here describing the Fermi sea with an interacting impurity) with a reference state ($\hat{H}_0$: non-interacting impurity) %
\footnote{As experiments are carried out at nonzero temperature, the initial state $\ket{\psi_0}$ needs to be replaced by the density matrix of the non-interacting Fermi sea at finite temperature and $S(t)$ is evaluated as a trace \cite{Wang2023_Functional}.}.
Ramsey interferometry probes the same many-body physics as frequency-domain spectroscopy \cite{Goold2011_Orthogonality, Knap2012_TimeDependent, Wang2023_Functional}, a well-established experimental probe of polarons \cite{Schirotzek2009_Observation, Kohstall2012_Metastability, Koschorreck2012_Attractive, Scazza2017_Repulsive, Yan2019_Boiling, DarkwahOppong2019_Observation, Fritsche2021_Stability, Ness2020_Observation, Jorgensen2016_Observation, Hu2016_Bose, Yan2020_Bose, Etrych2025_Universal}:
In the ideal case of coherent quench dynamics, the Ramsey contrast $S(t)$ and the injection spectrum $A(\omega)$ form a Fourier pair. Nevertheless, measuring the Ramsey response of the heavy Fermi polaron provides direct access to its distinct dynamical regimes \cite{Skou2022_Life}: 
At short times, the Ramsey signal is governed by the few-body dynamics underlying polaron formation, whereas at late times thermal dephasing dominates the coherent polaron dynamics. In the intermediate-time regime, after polaron formation and before thermal effects become dominant, the interferometric signal of the heavy Fermi polaron is expected to follow a universal scaling law resulting from the AOC \cite{Knap2012_TimeDependent}. This scaling can be observed only within a narrow time window constrained by the finite impurity mass and nonzero temperature. 
Moreover, time-domain interferometry and frequency-domain spectroscopy are subject to distinct resolution limits and experimental systematics. Their direct comparison on the same system provides a stringent, phase-sensitive test of the underlying many-body dynamics. %

Here, we use a mixture of heavy \Cs atoms immersed in a bath of quantum-degenerate fermionic \Li to realize the heaviest Fermi polaron accessible in a stable alkali-atom mixture, with a mass ratio of $m_\mathrm{Cs} / m_\mathrm{Li} \approx 22$. 
We employ time-domain interferometry to probe the dynamical evolution of the Fermi polaron, complementing conventional frequency-domain spectroscopy. 

The many-body Ramsey interferometry is carried out utilizing two internal spin states of the impurity atoms, where only one of them is interacting with the surrounding bath atoms, while the other one serves as a phase reference. The experiments then consist of bringing the impurity into an equal superposition of these two states (corresponding to a $\pi/2$ rotation in the pseudo-spin picture), letting the system evolve for some time $t$ before interfering the two wavefunctions with a second $\pi/2$-pulse as illustrated in Fig.~\ref{fig:Ramsey_Fig1}a.
Repeating the experiment, each time applying the second pulse with a different relative phase to the first one, enables the extraction of both amplitude and phase of the Ramsey signal $S(t) \equiv |S(t)| \ e^{i\varphi(t)}$.

Using an optical two-photon Raman transition to effectively couple the two internal impurity states allows for very fast pulses \cite{KromRautenberg2026_exp}, which in turn simplifies the interpretation of the interferometry as one can safely ignore the time evolution and interactions during the pulses. Complementary information is obtained by performing spin-echo \cite{Hahn1950_Spin} measurements, where a $\pi$-pulse is introduced after half of the free evolution period of the Ramsey sequence, effectively exchanging the roles of the two impurity states at that point. This protocol allows us to probe ensemble effects, such as thermal dephasing, over longer times while canceling the trivial part of the phase evolution %
and technical noise, in our case mainly caused by magnetic field fluctuations.

All measurements are performed on a sample of Cs  impurities that are located in a region of almost constant Li density so that they sample a Fermi sea with (local) Fermi energy $E_\mathrm{F}/h =\SI{32(4)}{\kilo\hertz}$, Fermi timescale $\tau_\mathrm{F} \equiv \hbar/E_\mathrm{F} = \SI{4.9(6)}{\micro\second}$ at a reduced temperature of $T / T_\mathrm{F}=\num{0.19+-0.03}$. The interactions between the spin-polarized Li atoms and one of the internal Cs states can be tuned via a broad magnetic Feshbach resonance while the interactions with the Cs reference state remain negligibly small.
Details of the sample, interaction tuning, spectroscopy, and data analysis can be found in Appendix~\ref{sec:methods}, see also Ref.~\cite{KromRautenberg2026_exp}.

In the first part of this paper (Sec.~\ref{sec:time-vs-frequency-domain}), we compare the measured Ramsey interferometry to previously recorded injection spectra \cite{KromRautenberg2026_spectroscopy} as well as theory predictions for a static impurity. 
In the second part (Sec.~\ref{sec:time-wise-interpretation}), we analyze the different regimes in the evolution of the polaron and their associated physical interpretation. The final part (Sec.~\ref{sec:Summary}) summarizes the results and gives an outlook.

\begin{figure}
    \centering
    \includegraphics[width=1\linewidth]{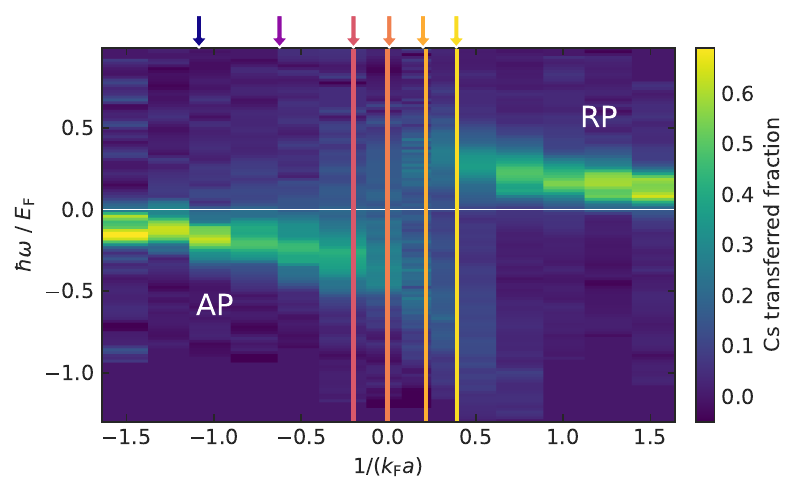}
    \caption{Color-coded injection spectrum of the heavy Fermi polaron from Ref.~\cite{KromRautenberg2026_spectroscopy}. The interaction strength is parametrized by $1/(k_\mathrm{F} a)$, where $k_\mathrm{F}$ denotes the Fermi momentum and $a$ the scattering length. One can clearly distinguish the attractive polaron (AP) branch at negative energies and the repulsive polaron (RP) at positive energies. The vertical solid lines indicate the interactions where Ramsey spectra are recorded, while the arrows mark the interactions for the spin-echo measurements.
    }
    \label{fig:Ramsey_Fig1C}
\end{figure}

\section{Time- vs. frequency-domain spectroscopy \label{sec:time-vs-frequency-domain}}

\begin{figure*}
    \includegraphics[width=1\linewidth]{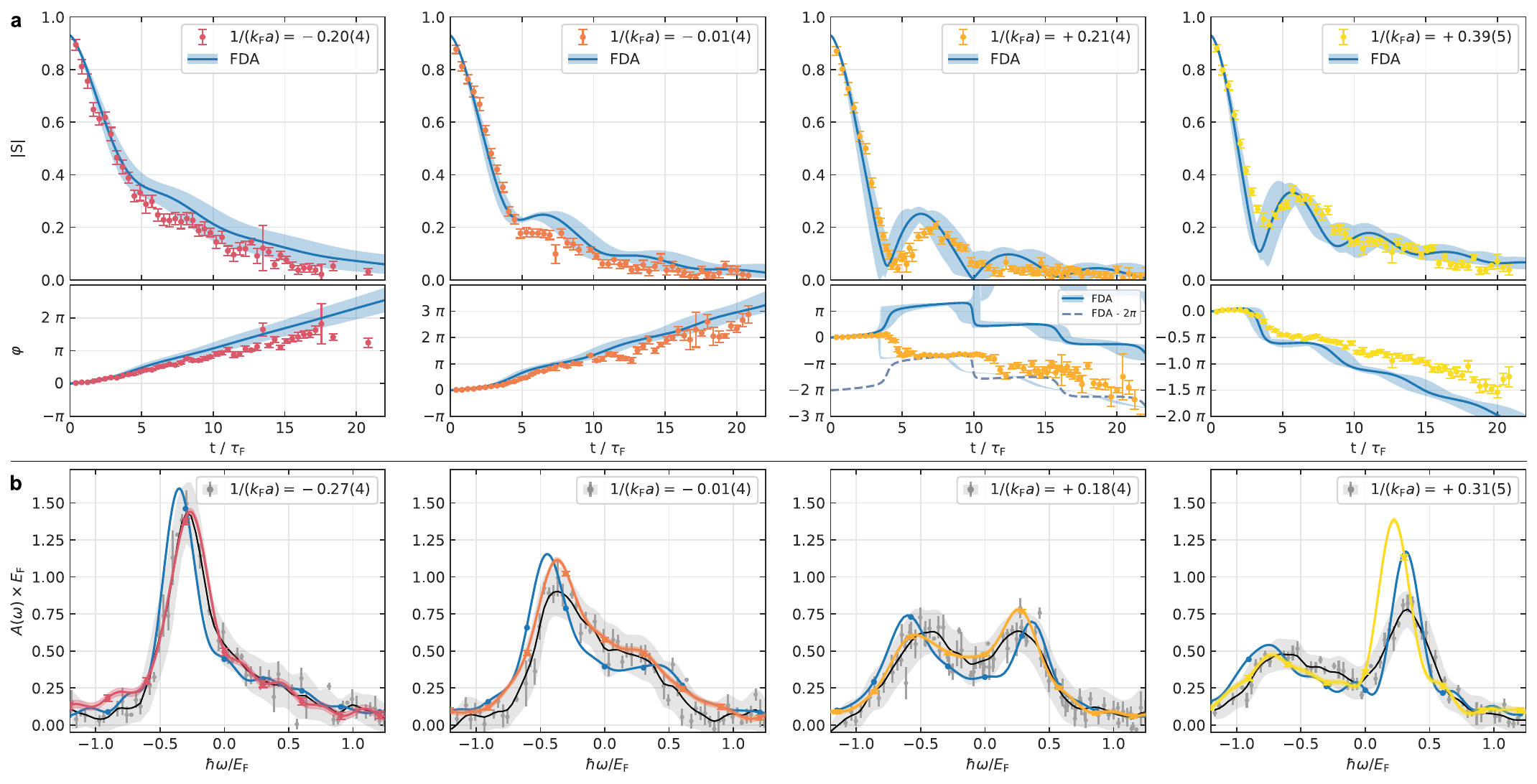}
    \caption{\textbf{(a)} Time-domain and \textbf{(b)} frequency-domain spectroscopy of the heavy Fermi polaron at different interaction parameters ranging from attractive (leftmost column) to repulsive (rightmost column) impurity-bath interactions. 
    The two top rows \textbf{(a)} show the results of the Ramsey interferometry (experimental data in the colors indicated by the vertical lines in Fig.~\ref{fig:Ramsey_Fig1C}) together with the FDA theory predictions (solid blue lines). Shown is the Ramsey amplitude $|S|$ (top row) and phase $\varphi$ (second row). The FDA is evaluated using the experimental parameters for Fermi energy, temperature, and interactions as given in the text and includes the finite experimental coherence time (see Appendix \ref{appendix:stability_noise}).
    The corresponding shaded regions correspond to the family of FDA predictions for parameters varied within the experimental uncertainties (dominated by the error on $\tau_\mathrm{F}$; note that phase unwrapping can cause the shaded region to appear as several distinct branches). For $1/(k_\mathrm{F}a) = \num[retain-explicit-plus=true]{+0.21(4)}$ the FDA phase is additionally shown offset by $-2\pi$ (dashed line) to account for the ambiguity of the phase. 
    The bottom row \textbf{(b)} shows the corresponding normalized frequency-domain spectra obtained from injection spectroscopy \cite{KromRautenberg2026_spectroscopy}. The mean of typically five measurements is shown as gray markers (error bars indicate the standard error of the mean) together with their moving average with a Gaussian window function (black solid line) and corresponding weighted standard deviation of the data in the window (shaded area). The Fourier transform of the measured Ramsey interference is plotted in the corresponding color to the data in \textbf{(a)} (numerical procedure and uncertainties as described in the text). %
    The solid blue line in (b) is calculated analogously from the FDA prediction for $S(t)$ in (a), \textit{i.e.} for $t\lesssim20\,\tau_\mathrm{F}$ and including the finite experimental coherence time (see text). 
    Note that the interaction parameters for injection and Ramsey measurements match only approximately, as indicated in the labels.}
    \label{fig:Ramsey_linlin}
\end{figure*}

Our previous work on the heavy Fermi polaron concentrated on the analysis of injection and ejection spectra, in particular on the extraction and interpretation of the polaron spectral function \cite{KromRautenberg2026_spectroscopy}.
The injection spectra for different interaction strengths, presented in Fig.~\ref{fig:Ramsey_Fig1C} and described in detail in Ref.~\cite{KromRautenberg2026_spectroscopy}, are accurately modeled by the functional determinant approach (FDA), which treats the impurity as static \cite{Goold2011_Orthogonality, Knap2012_TimeDependent, Schmidt2018_Universal, Wang2023_Functional, Drescher2024_Bosonic}, evaluated at the independently determined experimental temperature $T/T_\mathrm{F}\approx 0.2$. In the following, we compare the measured Ramsey signals with FDA calculations in the time domain and with the previously measured injection spectra in the frequency domain.

\subsection{Ramsey interferometry}

Fig.~\ref{fig:Ramsey_linlin}a shows the Ramsey interference signal of the heavy Fermi polaron realized in the Li-Cs system for four different interaction parameters in the regime of strong interactions close to unitarity. 
The corresponding interaction parameters are indicated as vertical lines in relation to the polaron spectrum in Fig.~\ref{fig:Ramsey_Fig1C} (the line colors correspond to the colors of the data points in Fig.~\ref{fig:Ramsey_linlin}).
For all measurements, the difference frequency of the Raman lasers driving the Ramsey sequence is set to match the bare Cs transition frequency ($\hbar \omega=0$ in Fig.~\ref{fig:Ramsey_Fig1C} and Fig.~\ref{fig:Ramsey_linlin}b).

For attractive interactions (leftmost column of Fig.~\ref{fig:Ramsey_linlin}), we observe a monotonic decay of the Ramsey contrast accompanied by an almost linear increase of the Ramsey phase with a positive slope. The latter indicates a positive detuning of the probe field to a single polaron branch at negative energies, \textit{cf.} Fig.~\ref{fig:Ramsey_Fig1C}. Tuning the impurity-bath interactions across resonance, from $1/(k_\mathrm{F}a) \approx0$ to strongly repulsive interactions $1/(k_\mathrm{F}a) \approx+0.2$ (two middle columns in Fig.~\ref{fig:Ramsey_linlin}), the repulsive polaron branch becomes increasingly pronounced, and the two excitation branches compete with comparable spectral weight --- visible as the double-peak structure shown in the third column of Fig.~\ref{fig:Ramsey_linlin}b.
This gives rise to a time-periodic modulation of the Ramsey contrast, characteristic of a quantum beat between the attractive and the repulsive polaron branch with a frequency corresponding to their energy difference \cite{Knap2012_TimeDependent, Schmidt2018_Universal, Morgen2025_Quantum}.
The phase evolution features extended periods of almost constant phase separated by fast jumps of around $\pi$ at the minima of $|S(t)|$. %
For weaker repulsive interactions (rightmost column), the slope of the phase evolution is now negative, indicating a negative detuning of the probe field to the dominating repulsive polaron branch.

In Fig.~\ref{fig:Ramsey_linlin}a we compare the measured Ramsey response to FDA predictions, shown as solid blue lines. 
The shaded error bands indicate the uncertainties on the FDA prediction considering the experimental uncertainties on the parameters $k_\mathrm{F}=[\SI{3040(180)}{\bohr}]^{-1}$, $T = \SI{290(21)}{\nano\kelvin}$, and $1/a$ \footnote{The uncertainties on the Li-Cs interactions include determination of magnetic field via spectroscopy on the bare Cs transition as well as uncertainties on the position of the Feshbach resonance \cite{KromRautenberg2026_exp}. Overall, the relative uncertainty on $1/a$ is negligibly small.}.  %
To facilitate a direct comparison between experiment and theory, we include the experimentally given, independently measured finite coherence time $\tau_\mathrm{ref} = \num{88(5)} \tau_\mathrm{F}$ by multiplying the theory predictions with $S_0\exp(-t/\tau_\mathrm{ref})$, \textit{cf.} Appendix~\ref{appendix:stability_noise}. This also accounts for a finite fidelity in state preparation, quantified by $S_0 \equiv |S(t=0)| = 0.93$.

Note that the FDA model directly predicts the time evolution of $S(t)$ from the overlap between interacting and non-interacting wavefunction, \textit{i.e.} it assumes infinitely fast $\pi/2$-pulses. %
Given that the Rabi frequency of the driving field exceeds the Fermi energy by more than an order of magnitude $\hbar \Omega_0 \gg E_\mathrm{F}$, corresponding to pulses much shorter than the Fermi time (\textit{cf.} Appendix~\ref{sec:methods}), this approximation is well justified.

Taking the experimental constraints into account, we find an overall good agreement with FDA theory, with the largest deviation in the slope of the phase for the repulsive interactions at $1/(k_\mathrm{F}a) \approx+0.4$ (similar deviations have been observed in early works on Li-K mixtures, \textit{cf.} Ref.~\cite{Cetina2016_Ultrafast}). Note that the $2\pi$ ambiguity in the definition of $\varphi$ mitigates the apparent mismatch between theory and experiment for $1/(k_\mathrm{F}a) \approx+0.2$ over a large range, as illustrated by the dashed line in the third column of Fig.~\ref{fig:Ramsey_linlin}a.
Small deviations from the theory predictions may stem from impurity-impurity interactions at finite impurity concentration \cite{Baroni2024_Mediated}. In our experiment, the impurity concentration is $\bar{n}_\mathrm{Cs}/\bar{n}_\mathrm{Li}\lesssim 0.2$. It is comparable to the one in Ref.~\cite{Cetina2016_Ultrafast}, where small deviations from the single-impurity limit were also reported in a K-Li mixture at resonant interactions.

\subsection{Comparison in the frequency domain} \label{subsec:frequency_domain}

The relation between the Ramsey contrast $S(t)$ and the spectral function $A(\omega)$ is formally given by \cite{Knap2012_TimeDependent}
\begin{equation} \label{eq:FT_Aw_St}
    A(\omega) = \frac{1}{\pi} \mathrm{Re} \int_0^\infty e^{i\omega t} S(t) \,\mathrm{d}t \ .
\end{equation}
This allows us to transform the measured Ramsey response of the heavy Fermi polaron (Fig.~\ref{fig:Ramsey_linlin}a) to the frequency domain (Fig.~\ref{fig:Ramsey_linlin}b) and compare it directly with previously measured injection spectra. Details of the experimental procedures to determine the spectral function are given in \cite{KromRautenberg2026_spectroscopy}. %
In the context discussed here, we need to consider the following experimental time scales:
The injection spectra are taken with a Blackman-shaped excitation pulse of \SI{372}{\micro\second}, yielding a Fourier resolution limit with a full width at half maximum of $0.135\,E_\mathrm{F}$. %
This pulse length has been chosen so that the spectral features are well resolved.
Note that this resolution limit is significantly above the frequency resolution of $0.023\,E_\mathrm{F}$ %
corresponding to the finite Ramsey coherence time $\tau_\mathrm{ref}$, see Appendix~\ref{appendix:stability_noise}. %

We apply a fast Fourier transform to the measured complex $S(t) = |S(t)| \ e^{i\varphi(t)}$ in Fig.~\ref{fig:Ramsey_linlin}a. To guarantee an evenly spaced grid, we employ piecewise linear interpolation between measured data points for both $|S(t)|$ and $\varphi(t)$. Outside the measurement range $S(t)$ is set to zero. To account for the uncertainties in amplitude and phase of the Ramsey signal, we sample each point from a normal distribution with the measured value as mean and its error as the standard deviation. From these, we obtain the colored solid lines in Fig.~\ref{fig:Ramsey_linlin}b as the mean of the numerically Fourier transformed samples and the shaded area around them as their standard deviation. The markers in the corresponding colors (including error bars) are obtained by the same procedure but without zero padding. This treatment does not take the systematic uncertainty on $E_\mathrm{F}$ (and thereby $1/(k_\mathrm{F}a)$ and $\tau_\mathrm{F}$) into account.

The FDA theory prediction for the spectral function is shown as the solid blue line in Fig.~\ref{fig:Ramsey_linlin}b. It is calculated via Eq.~(\ref{eq:FT_Aw_St}) using the FDA $S(t)$ %
shown in Fig.~\ref{fig:Ramsey_linlin}a, \textit{i.e.} including the finite experimental coherence times $S_0\exp(-t/\tau_\mathrm{ref})$, evaluated on the same time grid as the measured data. We find a similarly good agreement as in the time domain, where the observed oscillatory behavior after the Fourier transformation of both experimental data and FDA theory is %
caused by the finite observation time of $t\lesssim20\,\tau_\mathrm{F}$. %
Furthermore, the slight deviation in the slope of $\varphi(t)$ now shows up as a shifted peak position. The comparison in frequency domain also resolves the $2\pi$ ambiguity of $\varphi(t)$, \textit{cf.} third column of Fig.~\ref{fig:Ramsey_linlin}. Note that especially for the rightmost column, the interaction parameter for Ramsey and linear-response spectroscopy only match approximately. 

In Fig.~\ref{fig:Ramsey_linlin}b, we also include the measured injection spectra for similar interaction parameters (gray markers; error bars are standard error of the mean of typically five measurements, the solid black lines with corresponding shading are weighted mean and standard deviations of all measurements within a moving Gaussian window with a width of $0.05 E_\mathrm{F}$). The measured spectra have been rescaled to represent the spectral functions $A(\omega)$ \cite{KromRautenberg2026_spectroscopy} in order to facilitate direct comparison with the Fourier transform of the Ramsey interferometry.

Overall, we find good agreement between experimentally measured time- and frequency-domain spectra. %
Therefore, we can conclude that our findings for the heavy Fermi polaron are consistent with Eq.~(\ref{eq:FT_Aw_St}), confirming the identification of the measured Ramsey response with $S(t)$ on the one hand and the correct determination of $A(\omega)$ from injection spectra on the other hand.
Furthermore, we identify magnetic-field noise as a common limiting factor, constraining both coherence times in the time domain and spectral resolution in the frequency domain, \textit{cf.}\ Ref.~\cite{KromRautenberg2026_exp}.
This finite coherence time is much longer than typical timescales of Fermi polaron dynamics, allowing the interpretation of the observed evolution of the Ramsey contrast as genuine Fermi polaron dynamics.

\section{Dynamics of the heavy Fermi polaron \label{sec:time-wise-interpretation}}

In the following, we analyze the different regimes in the evolution of the Fermi polaron, that is governed by different time scales. At short times, the Fermi time $\tau_\mathrm{F}$ marks the transition from few-body dynamics underlying polaron formation to the many-body regime. At late times, large compared to the thermal time scale $\tau_\mathrm{th}= T_\mathrm{F}/T \times \tau_\mathrm{F}$, interferometric signals are dominated by thermal dephasing. 
To estimate when interferometry is influenced by changes in the impurity motion,
we consider the recoil time \cite{Cetina2016_Ultrafast} %
\begin{equation} \label{eq:tau_rec}
    \tau_\mathrm{rec} = \frac{9}{16} \frac{m_\mathrm{Cs}}{m_\mathrm{Li}} \tau_\mathrm{F} \approx 12 \tau_\mathrm{F} \ .
\end{equation}
At earlier times, we expect that the impurity's motion has little to no effect on the many-body dynamics thus the impurity can be treated as effectively static. In our experiment (and in contrast to Ref.~\cite{Cetina2016_Ultrafast}), this recoil time scale is larger than the thermal time scale $\tau_\mathrm{th} \approx 5 \tau_\mathrm{F}$ around which the onset of thermal dephasing is expected. This explains why finite temperature FDA theory, including the effects of thermal dephasing, accurately reproduces the observed dynamics over the entire time range.

\begin{figure}
    \centering
    \includegraphics[width=1\linewidth]{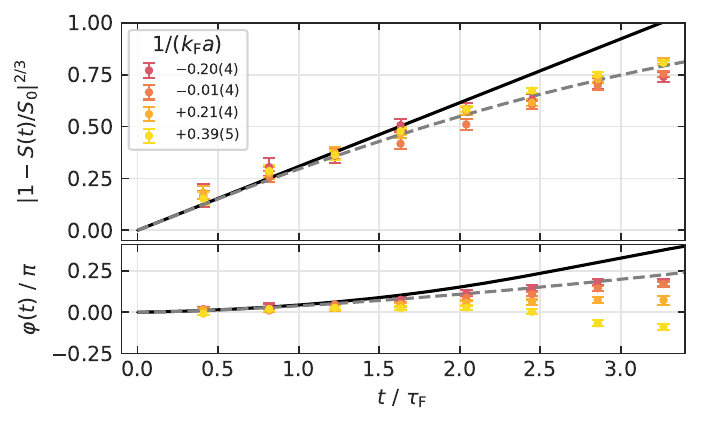}  %
    \caption{Short-time behavior of the Ramsey response $S(t)$ for different interactions in the strongly interacting regime. The black solid line is the two-body prediction of Ref.~\cite{Parish2016_Quantum} where $1-S(t) \propto (t/\tau_\mathrm{F})^{3/2}$, \textit{cf.} Eq.~\eqref{eq:early_time_St}. %
    We also compare to a two-body prediction for unitary interactions from Ref.~\cite{Drescher2021_Quench} (gray dashed line). %
    Both of these short-time predictions are expected to hold for $t \lesssim \tau_\mathrm{F}, \hbar/(k_\mathrm{B}T), (k_\mathrm{F} a)^2 \,m_r/m_\mathrm{Li}$.
    For the experimental data, $S_0=0.93$ accounts for a finite fidelity in state preparation, whereas for plotting the theory predictions we use $S_0=1$.
    } 
    \label{fig:Ramsey_short_time}
\end{figure}

For very short times $t \ll \tau_\mathrm{F}$, where two-body physics dominates, the Ramsey response is predicted to be independent of the impurity-bath scattering length and given by \cite{Parish2016_Quantum, Adlong2021_Signatures}
\begin{equation} \label{eq:early_time_St}
    S(t) \simeq 1 - \frac{8 e^{-i\pi/4} (m_\mathrm{Li}/m_r)^{3/2}}{9\pi^{3/2}} \left(\frac{t}{\tau_\mathrm{F}}\right)^{3/2} \ ,
\end{equation}
where $m_r =  m_\mathrm{Li} m_\mathrm{Cs} / (m_\mathrm{Li} + m_\mathrm{Cs})$ is the reduced mass. This result is universal, only requiring $t \ll \tau_\mathrm{F}, \hbar/(k_\mathrm{B}T)$ and sufficiently strong interactions $1/|k_\mathrm{F}a| < 1$. Note that in contrast to Ref.~\cite{Cetina2016_Ultrafast}, we do not need to account for finite range corrections because of the broad Li-Cs Feshbach resonance with $R^*=\SI{65.2}{\bohr}\ll1/k_\mathrm{F}$ \cite{Johansen2017_Testing, Ulmanis2015_Universality}.

In Fig.~\ref{fig:Ramsey_short_time}, 
we show that the measured early-time dynamics of the Ramsey signal is independent of the impurity-bath interactions. The data agree reasonably well with Eq.~\eqref{eq:early_time_St} (shown as solid black lines), despite the limited temporal resolution at times shorter than the Fermi timescale. 
Furthermore, we also compare our data to the early-time predictions of Ref.~\cite{Drescher2021_Quench}, which were originally derived for a Bose polaron but are expected to be independent of the bath statistics for $t\lesssim \tau_\mathrm{F}$. Using their result for independent particles at unitarity, \mbox{$ S(t) \approx \exp\left[8(m_\mathrm{Li}/m_r)^{3/2}/{(9\pi^{3/2})} \times (\mathrm{i} t/\tau_\mathrm{F})^{3/2}\right]$}, we find that also at later times $|S(t)|$ is still well approximated (gray dashed lines).
At intermediate times, the polaron dynamics deviate from these early-time predictions and many-body effects, such as the interference between the two polaron branches, become relevant.

\begin{figure}
    \centering
    \includegraphics[width=1\linewidth]{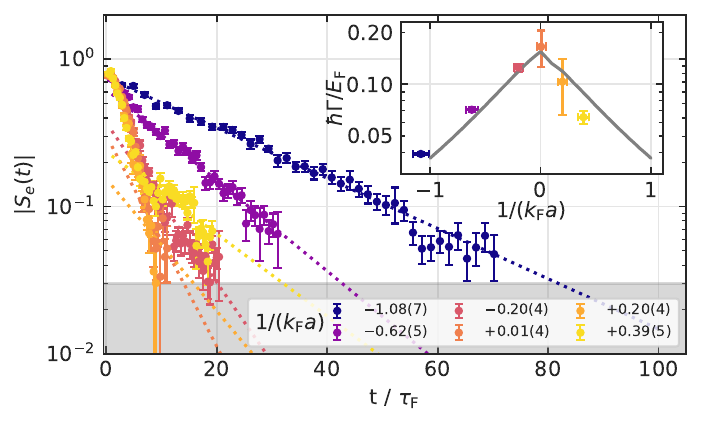}
    \caption{Spin-echo response of the heavy Fermi polaron for different interactions. The dotted lines in the corresponding colors are exponential fits of the form $|S_e(t)| \propto e^{-\Gamma t}$ for $t >7\tau_\mathrm{F}$. The fit results for $\Gamma$ are shown in the inset with the corresponding color. The gray lines in the inset are similar exponential fits on the long time decay of the FDA predictions for the Ramsey contrast at $T = 0.2T_\mathrm{F}$.}
    \label{fig:spinEcho_linlog}
\end{figure}

Before investigating this intermediate-time regime, we first discuss the limit of very late times, where for a sample at finite temperature $T$, thermal dephasing is expected to dominate. For times $t / \tau_\mathrm{F} \gg T_\mathrm{F}/T$, this thermal dephasing leads to an exponential decay of both Ramsey and spin-echo contrasts $|S_{(e)}(t)|\propto e^{-\Gamma t}$, where $\Gamma$ depends on interactions and temperature \cite{Schmidt2018_Universal}. %
Since spin-echo sequences allow for longer observation times, we analyze the dephasing dynamics of the spin-echo contrast $|S_e(t)|$ in the following (see Fig.~\ref{fig:spinEcho_linlog}).
Close to resonance the spin-echo contrast decays so rapidly that we can only use few data points in the range of $t > 7 \, \tau_\mathrm{F}$ \footnote{This fit range has been chosen to make sure that on the one hand only data points at $t > \hbar/(k_\mathrm{B}T)$ contribute at our expected $T/T_\mathrm{F} = 0.2$ and on the other hand enough data points are included to guarantee a robust fit} and for $|S_e(t)| > \num{3e-2}$, which leads to large uncertainties on $\Gamma$.

The inset in Fig.~\ref{fig:spinEcho_linlog} depicts the extracted thermal dephasing exponents, which match the prediction of FDA theory at $T/T_\mathrm{F} = 0.2$ (gray lines in the inset).
Since the thermal decay is largely independent of model assumptions, %
these results independently confirm the temperature determination of the sample. %
Quantitatively, the values of $\Gamma \ll \tau_\mathrm{F}^{-1}$ far away from resonance indicate long-lived quasi-particles, whereas on resonance, where $\Gamma$ reaches values on the order of $\tau_\mathrm{F}^{-1}$, the Fermi liquid picture of scattering quasi-particles breaks down \cite{Cetina2015_Decoherence}.

For a static impurity at zero temperature, Anderson \cite{Anderson1967_Infrared} found specific scaling laws connected to the scattering phase shift at the Fermi momentum $\delta_\mathrm{F}$ that also appear in Ramsey and spin-echo signals \cite{Knap2012_TimeDependent}.
Since in our case $k_\mathrm{F}R^*\ll1$ is negligible, $\delta_\mathrm{F} = -\tan^{-1}\left(k_\mathrm{F}a\right)$ only depends on the interaction parameter. The relevant \footnote{For repulsive interactions where the bound state is occupied, there is an additional scaling law with $\tilde{\alpha} = \left[\delta(k_\mathrm{F})/\pi + 1 \right]^2$ \cite{Knap2013_Dissipative, Adlong2021_Signatures}.} scaling exponent is then $\alpha=\delta_\mathrm{F}^2/\pi^2$ where the expected scaling law is $|S(t)|\propto t^{-\alpha}$ for the Ramsey and $|S_e(t)|\propto t^{-3\alpha}$ for the spin-echo response \cite{Knap2012_TimeDependent}.

\begin{figure}
    \centering
    \includegraphics[width=1\linewidth]{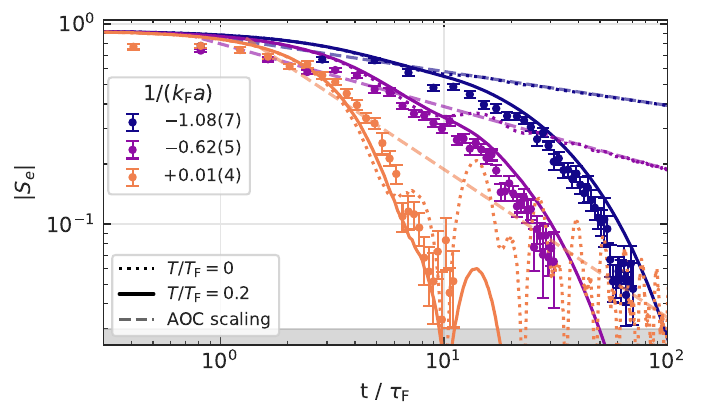}  %
    \caption{Spin-echo response of the heavy Fermi polaron for different interactions, data already shown in Fig.~\ref{fig:spinEcho_linlog}. The solid lines in the corresponding colors are FDA theory predictions, calculated close to the experimental temperature $T/T_\mathrm{F}=0.2$. The zero-temperature FDA predictions are shown as dotted lines in the corresponding colors to illustrate that the AOC scaling law predictions of the form $|S_e(t)| \propto t^{-3\alpha}$ (dashed lines), can only be observed at much lower temperatures \cite{Knap2012_TimeDependent, Schmidt2018_Universal}. %
    }
    \label{fig:spinEcho_loglog}
\end{figure}

Since these predictions only hold for the long time behavior at zero temperature and thermal dephasing masks coherent effects for times large compared to the inverse temperature, these scaling laws are experimentally challenging to observe.  
To test whether for intermediate times there is a window where we can observe the scaling laws, we show the measured spin-echo response at a few different interactions on a double-logarithmic scale in Fig.~\ref{fig:spinEcho_loglog}. For each interaction (color coded, \textit{cf.} arrows in Fig.~\ref{fig:Ramsey_Fig1C}) we compare the measurements to FDA predictions close to the experimental temperature (solid lines) as well as to the zero temperature prediction (dotted lines) that features the predicted power-law scaling (dashed lines). 
Comparing zero- and finite-temperature FDA predictions, we do not find an extended time-window to observe Anderson scaling (where the scaling law is close to the $T=0$ theory prediction and before this deviates from the finite temperature theory).
Nevertheless, we find that the measured data are very well reproduced by finite-temperature FDA --- a theory that intrinsically recovers the AOC in the zero-temperature limit.

The theory comparison in Fig.~\ref{fig:spinEcho_loglog} suggests that observing the AOC scaling law would require much lower temperatures to push the onset of thermal dephasing to later times. However, the comparison with recent theories extending the FDA to heavy but mobile impurities~\cite{Chen2025_MassGap, Ramos2026_MassGapFDA}, \textit{cf.} Appendix~\ref{appendix:AOC_scaling}, raises the question whether these scaling laws are observable in the Li-Cs mixture, even at zero temperature. For a finite impurity mass, this model predicts a nonzero quasiparticle residue even at zero temperature, that cuts off the power-law scaling at late times.

\section{\label{sec:Summary}Summary and Outlook}

In this work, we presented time-domain measurements of a heavy Fermi polaron realized in an ultracold Li-Cs mixture. By comparing Ramsey signals to both theory predictions and independently measured linear-response spectra, we could demonstrate the equivalence of time- and frequency-domain spectroscopy for this strongly interacting quantum many-body system. We furthermore found good agreement between Ramsey and spin-echo measurements and FDA theory across various dynamical regimes, from very early formation dynamics to thermal dephasing, thus excluding additional inhomogeneous dephasing mechanisms. Since FDA theory assumes a static impurity, this implies that the Cesium-Lithium polaron already behaves very closely to an infinitely heavy impurity. Still, the effects of finite temperature make it impossible to unambiguously observe the scaling laws predicted from the Anderson orthogonality catastrophe. %
The comparison with recent theories extending the FDA to heavy but mobile impurities \cite{Chen2025_MassGap, Ramos2026_MassGapFDA} seems to exclude the observation of these scaling laws in an extended time window using interferometry on the Li-Cs mixture, even at zero temperature. 

Future experiments employing state-dependent trapping to realize effectively immobile impurities \cite{Amaricci2025_Engineering} may offer an alternative, more favorable platform for observing Anderson orthogonality catastrophe physics through time-domain interferometric probes. Alternatively, probes that introduce their own energy scale and thereby circumvent the low-energy regime where thermal dephasing dominates, such as continuously driving the impurity between the two internal states, might reveal Anderson scaling also in the Li-Cs mixture \cite{Adlong2021_Signatures, RautenbergKrom2026_rabi}.

\section*{Acknowledgments}
We thank R.~Grimm, C.~Baroni, E.~Dobler, and G.~Zürn for technical discussions and E.~Lippi for early contributions to the experiment.
This work is funded by the Deutsche Forschungsgemeinschaft DFG (German Research Foundation) under Project-ID 273811115 – SFB 1225 ISOQUANT, and the Heidelberg Excellence Cluster STRUCTURES (EXC 2181/1 - 390900948). Support by the Heidelberg Center for Quantum Dynamics is gratefully acknowledged. M.R. and T.K. acknowledge support by the International Max Planck Research School for Quantum Dynamics in Physics, Chemistry and Biology (IMPRS-QD). R.S. is supported within the DFG scientific network `A(E)MP - Appearance of the Effective Mass in Polaron Models' (Grant No. 569490025), and M.R. acknowledges financial support from the German Academic Exchange Service (DAAD).

\FloatBarrier
\appendix

\section{Methods \label{sec:methods}}

\paragraph*{Sample and Raman spectroscopy.}
We prepare a sample of around \num{1000} \Cs impurities in their second to lowest Zeeman state Cs$\ket{2}$ that is essentially non-interacting with the surrounding \Li bath consisting of about \num{2e5} spin-polarized Li$\ket{2}$ atoms. The impurities are located in a region of almost constant Li density so that they sample a Fermi sea with (local) Fermi energy $E_\mathrm{F}=h \times \SI{32(4)}{\kilo\hertz}$, Fermi timescale $\tau_\mathrm{F} \equiv \hbar/E_\mathrm{F} = \SI{4.9(6)}{\micro\second}$, and Fermi temperature $T_\mathrm{F} \equiv E_\mathrm{F}/k_\mathrm{B}= \SI{1.56+-0.18}{\micro\kelvin}$. %
At a sample temperature of $T=\SI{290(21)}{\nano\kelvin}$, this corresponds to a reduced temperature of $T / T_\mathrm{F}=\num{0.19+-0.03}$. %
A two-photon optical Raman transition allows us to coherently transfer Cs atoms between their two lowest internal states with Rabi frequencies up to $\Omega_0 \approx 2\pi \times \SI{500}{\kilo\hertz}$, \textit{i.e.} far exceeding the energy scale of the polaron dynamics set by the Fermi energy $E_\mathrm{F}\approx h \times \SI{32}{\kilo\hertz}$. This allows us to drive very fast $\pi/2$-pulses with a pulse length of $\tau_{\pi/2} = \SI{661}{\nano\second} \ll \tau_\mathrm{F}$ thus justifying the interpretation of our measurements as being very close to the ideal Ramsey sequence with infinitely short pulses. The pulse length for $\tau_{\pi/2}$ is optimized by maximizing Cs transfer for a very short waiting time between two consecutive pulses with the same length and phase. %
Independent measurements of the Rabi frequency yield $\Omega_0 = 2\pi\times \SI{430(3)}{\kilo\hertz}$, indicating some transient behavior during the switching of the Raman light via AOM on the order of $\SI{50}{\nano\second}$. The spin-echo measurements at $1/(k_\mathrm{F}a)\approx-1$ and $1/(k_\mathrm{F}a)\approx-0.6$ were recorded using slightly different parameters of $\tau_{\pi/2} = \SI{759}{\nano\second}$ and $\Omega_0 = 2\pi\times \SI{376(2)}{\kilo\hertz}$.

The interactions between Cs$\ket{1}$ and Li$\ket{2}$ are tunable via an external magnetic offset field in the vicinity of a broad Feshbach resonance close to $\SI{888.6}{\gauss}$ \cite{Johansen2017_Testing, Ulmanis2015_Universality} and are parametrized by the Cs$\ket{1}$-Li$\ket{2}$ $s$-wave scattering length $a$. For the magnetic fields used in this work the Cs$\ket{2}$-Li$\ket{2}$ interactions are almost constant and weak ($a_\mathrm{Li\ket{2}-Cs\ket{2}} \approx \SI{-41}{\bohr}$), making Cs$\ket{2}$ a very good reference state for Ramsey and spin-echo sequences. 

\paragraph*{Ramsey and spin-echo sequence.}
We start each experiment by transferring Cs from the non-interacting Cs$\ket{2}$ state to an equal superposition of Cs$\ket{1}$ and Cs$\ket{2}$ using a $\pi/2$–pulse, cf. Fig.~\ref{fig:Ramsey_Fig1}{a}. For the Ramsey measurements, we then let the system evolve for a variable time $t$ before applying a second $\pi/2$-pulse with a relative phase $\phi$ as compared to the first pulse. Varying this relative phase enables us to extract the Ramsey signal (see below). 
For the spin-echo measurements, the evolution time $t$ is split in half in the sense that after $t/2$ we apply a $\pi$-pulse followed by another evolution time of $t/2$ before the sequence concludes with a second $\pi/2$-pulse as described before.
For both cases, we then measure the impurity magnetization $\mathcal{M} = (N_1-N_2)/(N_1+N_2)$, where $N_i$ is the number of Cs atoms in state Cs$\ket{i}$, determined by spin-resolved absorption imaging, see \cite{KromRautenberg2026_exp} for details.

\paragraph*{Extracting $S(t)$ from measured magnetization.}
As a function of the externally set phase $\phi$ of the second $\pi/2$-pulse, we extract both amplitude $|S|$ and phase $\varphi$ of the Ramsey contrast $S(t) \equiv |S| e^{i \varphi}$ for each time $t$ by fitting 
\begin{equation} \label{eq:Ramsey_fit}
    \mathcal{M} = |S| \cos(\phi - \varphi) \quad ,
\end{equation}
\textit{cf.} Fig.~\ref{fig:Ramsey_Fig1}{b}. This typically results in $>40$ individual measurements contributing to each experimental data point in Figs.~3–6, where markers and their error bars represent the optimal fit parameters and the corresponding fit uncertainties, respectively.

Since taking a complete Ramsey measurement at a fixed interaction strength takes up to $\num{24}$ hours, we also measure the phase of the Ramsey response $\varphi_\mathrm{ref}(t)$ of the bare Cs atoms without the surrounding bath, interleaved with the actual measurement. To account for slow drifts of the magnetic fields we show the measured phase of the interacting system after subtracting this reference phase in Figs.~3-4.

\section{System stability, sources of decoherence \label{appendix:stability_noise}}

To quantify the overall stability of the system, we determine a rate for loss of coherence of the impurity Ramsey contrast in the absence of the surrounding Li bath. The observed coherence-loss rate follows an exponential decay with a timescale $\tau_\mathrm{ref} = \SI{88(5)}\,\tau_\mathrm{F}$, consistent across all data sets. 

The corresponding estimate for the spectral resolution given in the main text is based on the fact that a Lorentzian lineshape %
in frequency domain with half width at half maximum $\Gamma_\mathrm{HWHM}$ translates to a decay in Ramsey contrast $|S(t)|\propto \exp({-\Gamma_\mathrm{HWHM} t})$. %
Inserting the finite Ramsey coherence time $\tau_\mathrm{ref} = \SI{88(5)}\,\tau_\mathrm{F}$, we obtain $2 \Gamma_\mathrm{HWHM} = 2/\tau_\mathrm{ref} = \num{0.023+-0.001} E_\mathrm{F}/\hbar = 2\pi\times\SI{0.74(10)}{\kilo\hertz}$.%

For the spin-echo measurement, we find essentially no decay in the measurement range up to $t \leq 70\,\tau_\mathrm{F}$, consistent with a decay timescale of  $\tau_{\mathrm{ref},\,e} = \num{630(70)}\,\tau_\mathrm{F}$. We interpret this mismatch as another indication that the Ramsey coherence is mainly limited by shot-to-shot magnetic field fluctuations that lead to a slightly different detuning to the bare Cs transition in each realization of the experiment. Since the spin-echo protocol is not sensitive to this detuning, this dephasing is canceled in spin-echo measurements. 

Furthermore, we observe no atom loss or decay from Cs$\ket{2}$ to Cs$\ket{1}$ on the timescale of the experiments, see also Ref.~\cite{KromRautenberg2026_exp}.
In particular, we find that at the typical strong interactions investigated in this work, the aforementioned technically limited decoherence happens on much longer timescales compared to the dephasing due to interactions with the quantum bath. %

\begin{figure}
    \centering
    \includegraphics[width=1\linewidth]{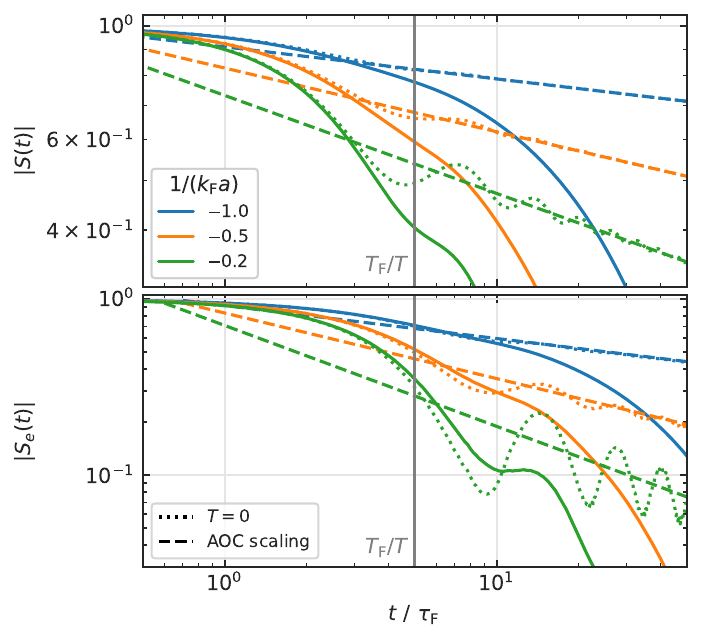}
    \caption{FDA theory predictions for Ramsey contrast $|S(t)|$ (top) and spin-echo response $|S_e(t)|$ (bottom) for different interactions (color coded) and temperatures (solid lines: $T/T_\mathrm{F}=0.2$, dotted: $T=0$) together with the expected AOC scaling law (dashed). The vertical gray line marks $t/\tau_\mathrm{F} = T_\mathrm{F}/T$.}
    \label{fig:AOC_scaling_expectations}
\end{figure}

\section{AOC scaling expectations} \label{appendix:AOC_scaling}

The time range in which the AOC scaling law can be observed is limited by thermal dephasing at finite temperature $T$ to times $t/\tau_\mathrm{F} \lesssim T_\mathrm{F}/T$. Comparing to FDA theory predictions (exact for infinitely heavy impurities) one can see that the finite temperature curves deviate from the $T=0$ predictions (featuring the AOC scaling) already much earlier than the zero-temperature prediction exhibits a power-law scaling, as illustrated in Fig.~\ref{fig:AOC_scaling_expectations}. 

\begin{figure}[t]
    \centering
    \includegraphics[width=1\linewidth]{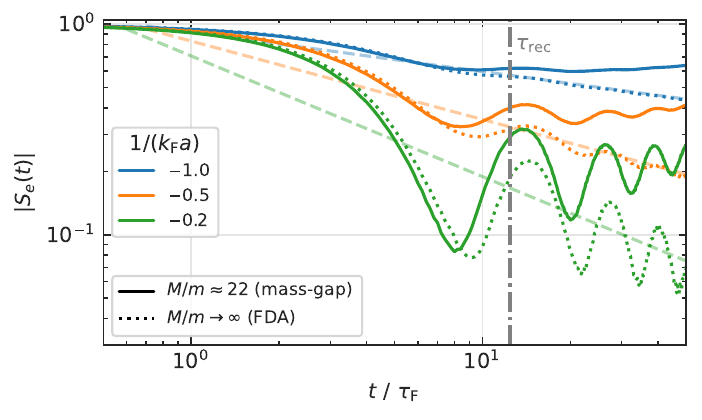}
    \caption{Zero-temperature theory predictions for the expected spin-echo response for the Li-Cs mass-ratio (solid lines; calculated within the mass-gap model) and for an infinitely heavy impurity (dotted lines; calculated within FDA). Only for the latter case one finds a clear window to observe the Anderson orthogonality scaling law, while for the finite mass case, the spin-echo predictions start to deviate around the recoil time $\tau_\mathrm{rec}$, \textit{cf.} Eq.~\eqref{eq:tau_rec}. %
    }
    \label{fig:SpinEcho_massgap_vs_FDA_T0}
\end{figure}

A recent extension to the static-impurity FDA theory, the so-called mass-gap description of the heavy, but mobile Fermi polaron, can take the finite impurity mass into account \cite{Chen2025_MassGap, Ramos2026_MassGapFDA}. This model features a non-zero quasiparticle residue $Z$ at zero temperature, which cuts off the AOC scaling for long times. This makes it essentially impossible to observe a clear AOC scaling law in an extended time window for the Li-Cs mass ratio, as illustrated in Fig.~\ref{fig:SpinEcho_massgap_vs_FDA_T0}.

\FloatBarrier
\bibliography{main}%

\end{document}